\documentclass[11pt,a4paper]{article}

\usepackage[utf8]{inputenc}
\usepackage[T1]{fontenc}
\usepackage{lmodern}
\usepackage[margin=1in]{geometry}
\usepackage{amsmath,amssymb,amsfonts,bm}
\usepackage{booktabs}
\usepackage{tabularx}
\usepackage{algorithm}
\usepackage{algpseudocode}
\usepackage{tikz}
\usetikzlibrary{arrows.meta,positioning,shapes.geometric,fit,backgrounds}
\usepackage[colorlinks=true,linkcolor=blue!60!black,citecolor=blue!60!black,urlcolor=blue!60!black]{hyperref}

\usepackage{enumitem}
\setlist[enumerate]{itemsep=4pt, parsep=\parskip, topsep=4pt}
\setlist[itemize]{itemsep=4pt, parsep=\parskip, topsep=4pt}

\newcommand{\bu}{\boldsymbol{u}}
\newcommand{\bx}{\boldsymbol{x}}
\newcommand{\br}{\boldsymbol{r}}
\newcommand{\bX}{\boldsymbol{X}}
\newcommand{\bv}{\boldsymbol{v}}
\newcommand{\bw}{\boldsymbol{w}}
\newcommand{\bW}{\boldsymbol{W}}
\newcommand{\bG}{\boldsymbol{G}}
\newcommand{\bJ}{\boldsymbol{J}}
\newcommand{\bI}{\boldsymbol{I}}
\newcommand{\bS}{\boldsymbol{S}}
\newcommand{\bOmega}{\boldsymbol{\Omega}}
\newcommand{\bR}{\boldsymbol{R}}
\newcommand{\bfnn}{\boldsymbol{f}}
\newcommand{\bSigma}{\boldsymbol{\Sigma}}
\newcommand{\bB}{\boldsymbol{B}}

\newcommand{\ub}{\overline{\boldsymbol{u}}_\ell}
\newcommand{\ubpred}{\overline{\boldsymbol{u}}_\ell^{\mathrm{pred}}}
\newcommand{\tX}{\widetilde{\boldsymbol{X}}}
\newcommand{\hJ}{\widehat{\boldsymbol{J}}}
\newcommand{\dd}{\mathrm{d}}
\newcommand{\tr}{\mathrm{tr}}
\newcommand{\ReNum}{\mathrm{Re}}
\newcommand{\CFL}{\mathrm{CFL}}

\title{\textbf{A Stochastic Backward-Cone Closure for Turbulence at Infinite Reynolds Number}}
\author{Bogdan Teaca\thanks{Contact: \texttt{bteaca@gmail.com}}}
\date{}

\begin{document}

\maketitle

\begin{abstract}
Simulating three-dimensional incompressible turbulence at infinite Reynolds number ($\mathrm{Re} \to \infty$) is intractable via Direct Numerical Simulation (DNS): as kinematic viscosity vanishes ($\nu \to 0$), the Kolmogorov scale $\eta \to 0$, and the velocity field loses classical differentiability. Conversely, conventional Large Eddy Simulation (LES) relies on phenomenological eddy viscosities that struggle with backscatter and non-equilibrium subfilter transport. Here, we introduce a hybrid Eulerian-Lagrangian macro-stepping closure grounded in the Constantin-Iyer stochastic Lagrangian formulation and spontaneous stochasticity. Exploiting the scale separation between advective sweeping ($\Delta t_{\mathrm{CFL}}$) and the filter-scale eddy turnover time $\tau_\ell \sim (\ell^2/\varepsilon)^{1/3}$, we evolve a smooth, filtered carrier field over short macro-intervals $T_1 \lesssim \tau_\ell$ and reconstruct subfilter transport using backward-in-time stochastic trajectories. Driven by a finite-correlation-time Ornstein-Uhlenbeck (OU) model designed to approximate inertial-range relative dispersion, these trajectories form a backward dispersion cone whose sampled initial velocity vectors are pulled forward via a unimodular tangent-linear deformation Jacobian and projected onto the divergence-free, momentum-preserving subspace. Comparing the carrier predictor against the stochastic reconstruction yields an energy-based diagnostic to dynamically update the dissipation parameter $\varepsilon$, while the ensemble covariance provides a structural proxy for subfilter stress and local energy flux $\Pi_\ell$. By decoupling large-scale advection from subfilter dispersion on a coarse grid, this architecture promises orders-of-magnitude speedups over large DNS resolutions and a viable path to simulating intractable Reynolds numbers. Finally, we demonstrate that the framework serves as an end-to-end differentiable, conservation-constrained inductive bias for Scientific Machine Learning.
\end{abstract}

%%%%%
\section{Introduction: The Infinite-Reynolds-Number Barrier}

The numerical simulation of fully developed, three-dimensional incompressible turbulence at high Reynolds numbers ($\ReNum = UL/\nu \gg 1$) remains a central bottleneck in fluid mechanics and applied mathematics. According to Kolmogorov's 1941 phenomenology (K41)~\cite{kolmogorov1941}, kinetic energy injected at the integral length scale $L$ cascades through an inertial subrange down to the Kolmogorov dissipation microscale $\eta = (\nu^3/\varepsilon)^{1/4}$, where $\varepsilon$ denotes the mean rate of kinetic energy dissipation.

In the asymptotic inviscid limit ($\ReNum \to \infty$, $\nu \to 0$), the inertial range spans an infinite hierarchy of spatial scales ($\eta \to 0$). Under K41 scaling, the velocity field $\bu(\bx,t)$ ceases to be classically differentiable ($C^1$), degenerating into a rough vector field with approximate H\"older exponent $h \approx 1/3$---corresponding to the inertial-range energy spectrum $E(k) = C_K \varepsilon^{2/3} k^{-5/3}$---while maintaining a strictly positive dissipative anomaly ($\varepsilon = \lim_{\nu \to 0} \nu \langle |\nabla \bu|^2 \rangle > 0$) consistent with Onsager's conjecture~\cite{onsager1949}. This mathematical roughness creates three severe obstacles for traditional numerical methods:

\begin{enumerate}
    \item \textbf{Intractability of Direct Numerical Simulation (DNS):} Because spatial degrees of freedom scale as $(L/\eta)^3 \propto \ReNum^{9/4}$ under K41 estimates, even state-of-the-art simulations on $4096^3$ grids are restricted to moderate Taylor-microscale Reynolds numbers ($\ReNum_\lambda \sim 10^3$). Over $99\%$ of the computational effort in high-resolution DNS is spent resolving viscous dissipation scales merely to act as an energy sink; no finite Eulerian grid can capture the asymptotic $\ReNum \to \infty$ limit.

    \item \textbf{Closure Deficiencies in Large Eddy Simulation (LES):} Applying a smooth spatial low-pass filter $G_\ell$ of width $\ell$ decomposes the rough velocity field into an infinitely differentiable ($C^\infty$) resolved component $\ub = G_\ell * \bu$ and a rough subfilter fluctuation $\bu'_\ell = \bu - \ub$. Evolving $\ub$ requires modeling the subfilter-scale (SFS) stress tensor $\tau_{ij} = \overline{u_i u_j}_\ell - \overline{u}_{i,\ell}\overline{u}_{j,\ell}$. Without an accurate closure, forward energy transfer stalls at the filter cutoff wavenumber $k_c \sim \pi/\ell$, causing unphysical energy accumulation (spectral blocking) and rapid phase decorrelation. Standard functional closures, such as Smagorinsky eddy viscosity, enforce a purely dissipative drain at the expense of local backscatter and structural fidelity.

    \item \textbf{Lagrangian Spontaneous Stochasticity:} In rough velocity fields lacking Lipschitz continuity, classical Picard--Lindel\"of uniqueness for ordinary differential equations fails~\cite{lejan2002}. Fluid particle trajectories $\bX(t)$ governed formally by $\dd\bX/\dd t = \bu(\bX(t), t)$ exhibit \emph{spontaneous stochasticity}~\cite{eyink2015,drivas2017}: parcels originating from the same limiting location separate explosively in finite time according to Richardson's $t^3$ relative dispersion law, $\langle |\bX_1(t) - \bX_2(t)|^2 \rangle = g\varepsilon t^3$~\cite{richardson1926,sawford2001}. Consequently, single deterministic characteristics advected solely by $\ub$ cannot capture turbulent subfilter mixing.
\end{enumerate}

To overcome these limitations, we introduce a hybrid Eulerian--Lagrangian macro-stepping closure that exploits the temporal scale separation between large-scale advective sweeping and filter-scale eddy turnover. In plain terms, rather than resolving an infinite cascade of tiny eddies on an impossibly fine grid, the method steps the smooth, large-scale flow forward in short bursts and then traces a bundle of random paths backward in time---forming a spreading cone into the surrounding fluid. Pulling the initial velocity vectors forward along these deformed paths and averaging over the bundle reconstructs the unresolved small-scale transport while enforcing macroscopic conservation laws. Because this formulation replaces vanishing molecular diffusion with an inertial-range dispersion model, it acts as a phenomenological closure whose quantitative fidelity and rollout stability must be established through dedicated numerical benchmarks.

%%%%%
\section{Theoretical Foundation and Conceptual Framework}

The proposed closure is inspired by the stochastic Lagrangian representation of the incompressible Navier--Stokes equations established by Constantin and Iyer~\cite{constantin2008,constantin2011} and extended to rough, infinite-$\ReNum$ flows via Eyink and Drivas's generalized Lagrangian flows~\cite{drivas2017}. In the exact Constantin--Iyer identity, viscous diffusion is represented by Brownian trajectories scaled by $\sqrt{2\nu}$. In the inviscid $\ReNum \to \infty$ limit, molecular diffusion vanishes; rather than retaining Brownian noise, we replace it with an inertial-range stochastic process calibrated to turbulent relative dispersion. This replacement constitutes a phenomenological modeling hypothesis rather than an exact identity following from the Constantin--Iyer theorem.

The practical viability of a backward-trajectory closure relies on a critical separation of timescales when a rough velocity field is filtered at scale $\ell$:

\begin{itemize}
    \item \textbf{Short-Time Relative Confinement ($t < \tau_\ell$):} Subtracting advective sweeping along the smooth carrier trajectory $\overline{\bX}(t)$, the relative displacement $\delta \bX^{(m)}(t) = \bX^{(m)}(t) - \overline{\bX}(t)$ evolves via a finite-correlation-time stochastic velocity model calibrated to approximate Richardson's $t^3$ inertial-range dispersion. While its characteristic spread $r(t)$ stays below $\ell$, the ensemble remains confined to a localized neighborhood where $\nabla \ub$ varies smoothly despite rough subfilter fluctuations.
    \item \textbf{Separation Threshold ($\tau_\ell$):} The stochastic trajectories detach from the smooth carrier skeleton when $r(t)$ reaches the filter width $\ell$ ($\ell^2 \sim \varepsilon \tau_\ell^3$), defining the filter-scale eddy turnover time:
    \begin{equation}
        \tau_\ell \sim \left(\frac{\ell^2}{\varepsilon}\right)^{1/3} \sim T_L \left(\frac{\ell}{L}\right)^{2/3},
        \label{eq:tau_ell}
    \end{equation}
    where $T_L \sim L/U$ is the integral large-eddy turnover time, with proportionality constants absorbed into the calibration.

    \item \textbf{Discrete Multi-Step Predictability Window:} In an explicit Eulerian solver constrained by the Courant--Friedrichs--Lewy ($\CFL$) condition $\Delta t = \CFL \cdot \Delta x / U$, the time step is dictated by the large-scale sweeping velocity $U$ rather than the slower subfilter velocity scale $u'_\ell \sim U(\ell/L)^{1/3}$. Consequently, $\tau_\ell$ spans multiple discrete fine-scale steps:
    \begin{equation}
        N_{\mathrm{steps}} = \frac{\tau_\ell}{\Delta t} \approx \frac{\alpha}{\CFL} \left(\frac{L}{\ell}\right)^{1/3},
        \label{eq:n_steps}
    \end{equation}
    where $\ell = \alpha \Delta x$. For typical high-Reynolds-number scale separations ($L/\ell \sim 10^2\text{--}10^3$), $N_{\mathrm{steps}}$ spans tens of time steps.
\end{itemize}

This scale separation motivates a \textbf{two-level macro-stepping predictor--corrector algorithm}. Over a macro-interval $T_1 = K\Delta t \lesssim \tau_\ell$, an unclosed Eulerian evolution of $\ub$ provides a smooth carrier predictor. At $t = T_1$, we launch $M$ stochastic trajectories backward to $t = 0$, fanning out into a \textbf{backward dispersion cone} of characteristic radius $r(T_1) \sim \ell$. Pulling the initial velocity vectors forward along these paths via tangent-linear deformation and averaging over the ensemble reconstructs the unresolved subfilter transport before spectral blocking can corrupt the carrier field.

%%%%%
\section{Mathematical Formulation}

Consider the incompressible velocity field $\bu(\bx,t)$ on a periodic domain $\Omega = [0, L]^3$, filtered via a spatial Gaussian kernel
\begin{equation}
    G_\ell(\br) = \left(\frac{6}{\pi \ell^2}\right)^{3/2} \exp\left(-\frac{6|\br|^2}{\ell^2}\right),
    \label{eq:gaussian_filter}
\end{equation}
such that $\ub = G_\ell * \bu$. Given the filtered state $\ub(\bx, 0)$ at macro-time $t = 0$, the update to $T_1 = K\Delta t$ ($T_1 \lesssim \tau_\ell$) proceeds in three coupled stages.

\subsection{Eulerian Carrier Predictor ($s : 0 \to T_1$)}

Across the macro-interval $s \in [0, T_1]$, we advance the smooth filtered field via $K$ sub-steps of the unclosed filtered Navier--Stokes/Euler system:
\begin{equation}
    \partial_s \ubpred + \mathbb{P}\left[(\ubpred \cdot \nabla)\ubpred\right] = \nu \nabla^2 \ubpred, \qquad \nabla \cdot \ubpred = 0,
    \label{eq:carrier_pde}
\end{equation}
with initial condition $\ubpred(\bx, 0) = \ub(\bx, 0)$ and $\nu \to 0$ in the inviscid limit, where $\mathbb{P} = \bI - \nabla\nabla^{-2}\nabla\cdot$ denotes the Leray--Hodge divergence-free projection operator. Evaluated on a de-aliased coarse grid with cutoff wavenumber $k_c \sim \pi/\ell$, this intentionally unclosed auxiliary predictor supplies the carrier velocity $\ubpred(\bx, s_k)$ and its gradient tensor $G_{ij}(\bx, s_k) = \partial_{x_j}\overline{u}_{i,\ell}^{\mathrm{pred}}(\bx, s_k)$ at each sub-step $s_k = k\Delta t$ ($k = 0, \dots, K$).

\subsection{Backward Stochastic Lagrangian Cone ($\tau : 0 \to T_1$)}

Defining positive backward elapsed time $\tau = T_1 - s \in [0, T_1]$ ($\dd\tau = -\dd s > 0$), we model subfilter dispersion with finite velocity correlation time rather than standard Brownian positional diffusion ($\propto \tau^1$). Thus, the backward particle positions $\tX^{(m)}(\tau)$ remain $C^1$-continuous in $\tau$ while their Lagrangian subfilter velocities execute a $C^{1/2}$ Ornstein--Uhlenbeck random walk~\cite{pope1994,sawford2001}.

At each target grid node $\bx$ at $\tau = 0$ ($s = T_1$) on macro-step $n$, we initialize an ensemble of $m = 1, \dots, M$ particles at $\tX^{(m)}(0) = \bx$ with isotropic inertial-range velocity fluctuations:
\begin{equation}
    \bv'^{(m)}(0) \sim \mathcal{N}(\bm{0}, \sigma_{u,n}^2 \bI), \qquad \sigma_{u,n}^2 = \frac{2}{3} C_K (\varepsilon_n \ell)^{2/3},
    \label{eq:ou_init}
\end{equation}
where $C_K \approx 1.5$ is the Kolmogorov constant. Each trajectory integrates forward in backward-time $\tau \in [0, T_1]$ via the coupled stochastic differential equations~\cite{pope1994}:
\begin{align}
    \dd\bv'^{(m)}(\tau) &= -\frac{\bv'^{(m)}(\tau)}{\tau_{\ell,n}}\,\dd\tau + \sqrt{C_0 \varepsilon_n}\,\dd\bW_\tau^{(m)}, \label{eq:ou_vel} \\
    \dd\tX^{(m)}(\tau) &= -\left[\ubpred\big(\tX^{(m)}(\tau), T_1 - \tau\big) + \bv'^{(m)}(\tau)\right]\dd\tau, \label{eq:ou_pos}
\end{align}
where $\tau_{\ell,n} = (\ell^2/\varepsilon_n)^{1/3}$, $\bW_\tau^{(m)}$ are independent three-dimensional Wiener processes, and $C_0 \approx 4\text{--}6$ is the universal Lagrangian velocity structure constant~\cite{pope1994,yeung2002}. Both $\sigma_{u,n}^2$ and the OU stationary componentwise variance $\sigma_{\mathrm{stat}}^2 = \frac{1}{2}C_0\varepsilon_n\tau_{\ell,n} = \frac{1}{2}C_0(\varepsilon_n\ell)^{2/3}$ follow Kolmogorov scaling (coinciding when $C_0 = \frac{4}{3}C_K$, and otherwise relaxing toward $\sigma_{\mathrm{stat}}^2$ over $\tau_{\ell,n}$). Thus, the OU process provides a finite-correlation-time model calibrated to approximate inertial-range relative dispersion over the macro-step. Realizations are generated in antithetic pairs $(\pm \bv'^{(m)}(0), \pm \dd\bW_\tau^{(m)})$~\cite{kloeden1992} to eliminate first-order Monte Carlo drift and reduce variance.

%%%%%
\subsection{Tangent-Linear Deformation Pull-Back, Conservation, and Projection}

Because velocity is a dynamical vector field subject to vortex stretching and non-local pressure gradients, initial velocity vectors sampled at the backward landing coordinates $\tX^{(m)}(T_1)$ ($s = 0$) cannot be advected as passive scalars. Motivated by the Weber--Constantin--Iyer pull-back representation~\cite{constantin2008}, we adopt a closure ansatz in which each sampled vector is transported forward along its OU-perturbed trajectory by the transpose of the spatial deformation Jacobian $J_{ij}^{(m)}(\tau) = \partial \widetilde{X}_i^{(m)}(\tau) / \partial x_j$. Differentiating Eq.~\eqref{eq:ou_pos} with respect to the arrival coordinate $\bx$ (noting that the additive stochastic increments are spatially uniform) yields the tangent-linear matrix ODE in backward time $\tau$:
\begin{equation}
    \frac{\dd\bJ^{(m)}(\tau)}{\dd\tau} = -\bG\big(\tX^{(m)}(\tau), T_1 - \tau\big)\,\bJ^{(m)}(\tau), \qquad \bJ^{(m)}(0) = \bI,
    \label{eq:jacobian_ode}
\end{equation}
integrated from $\tau = 0$ to $\tau = T_1$ alongside $\tX^{(m)}(\tau)$ via a second-order Heun predictor--corrector scheme~\cite{kloeden1992}, exploiting the coincidence of It\^o and Stratonovich calculus under additive noise.

Since the additive stochastic perturbations are spatially uniform, $\tr(\bG) = 0$ ensures that $\det(\bJ^{(m)}(\tau)) = 1$ identically in continuous time via Liouville's formula. To suppress minor volumetric drift from finite-step integration and grid interpolation, we normalize the terminal Jacobian while preserving its anisotropic deformation:
\begin{equation}
    \hJ^{(m)} = \frac{\bJ^{(m)}(T_1)}{\det\big(\bJ^{(m)}(T_1)\big)^{1/3}}.
    \label{eq:jacobian_norm}
\end{equation}
Defining the pulled-back ensemble vectors $\bw^{(m)}(\bx) = (\hJ^{(m)})^T \ub(\tX^{(m)}(T_1), 0)$, the reconstructed velocity field at $(\bx, T_1)$ is obtained via
\begin{equation}
    \ub(\bx, T_1) = G_\ell * \mathbb{P}_0 \left[\frac{1}{M}\sum_{m=1}^{M} \bw^{(m)}(\bx)\right],
    \label{eq:reconstruct}
\end{equation}
where $\mathbb{P}_0$ denotes the Leray projection with the zero-wavenumber Fourier mode locked to $\widehat{\overline{\bu}}_\ell(\bm{0}, T_1) = \widehat{\overline{\bu}}_\ell(\bm{0}, 0)$ (see Figure~\ref{fig:macro_step}). Provided the discrete filter and projection preserve the zero mode, Eq.~\eqref{eq:reconstruct} enforces exact kinematic incompressibility ($\nabla \cdot \ub = 0$) and global linear momentum conservation at finite $M$. While ensemble averaging over the dispersion ball can reduce resolved kinetic energy via Jensen's inequality, it does not guarantee the physical cascade rate or reproduce the dissipative anomaly---motivating the dynamic energy-flux closure below.

%%%
\begin{figure}[htbp]
\centering
\begin{tikzpicture}[>=Stealth, font=\small]
    \draw[dashed, gray!60] (-4.7,-2.4) -- (-4.7,2.6) node[above, text=black] {$s = 0$ ($\tau = T_1$)};
    \draw[dashed, gray!60] (4.7,-2.4) -- (4.7,2.6) node[above, text=black] {$s = T_1$ ($\tau = 0$)};

    \fill[orange!8] (4.7,0) -- (-4.7,1.25) arc (90:270:0.40cm and 1.25cm) -- cycle;

    \fill[orange!15, draw=orange!75!black, thick] (-4.7,0) ellipse (0.40cm and 1.25cm);
    \fill[orange!75!black] (-4.7,0) circle (1.8pt);
    \node[left=0.50cm of {(-4.7,0.05)}, align=right, text=orange!75!black] {\textbf{Dispersion Ball}\\Radius $r(T_1) \sim \ell$\\[4pt]\footnotesize Sample $\ub(\tX^{(m)}(T_1), 0)$};

    \fill[black] (4.7,0) circle (2.2pt);
    \node[right=0.22cm of {(4.7,0)}, align=left] {\textbf{Target Node $\bx$}\\\footnotesize Start: $\tX^{(m)}(0) = \bx$\\\footnotesize $\bJ^{(m)}(0) = \bI$};

    \draw[->, blue!70!black, very thick] (-4.7,0) -- (4.62,0) node[midway, above=1.35cm, align=center, text=blue!70!black] {\textbf{1. Eulerian Carrier Predictor} ($s : 0 \to T_1$, $K$ sub-steps)\\\footnotesize Advance $\ubpred(\bx,s)$ \& store $\bG = \nabla \ubpred$};

    \draw[->, orange!80!black, thick] (4.65,0.03) .. controls (1.5,0.48) and (-1.5,0.94) .. (-4.62,1.02);
    \draw[->, orange!80!black, thick] (4.65,0.01) .. controls (1.5,0.22) and (-1.5,0.42) .. (-4.62,0.48);
    \draw[->, orange!80!black, thick] (4.65,-0.01) .. controls (1.5,-0.22) and (-1.5,-0.42) .. (-4.62,-0.48);
    \draw[->, orange!80!black, thick] (4.65,-0.03) .. controls (1.5,-0.48) and (-1.5,-0.94) .. (-4.62,-1.02);
    \node[below=1.35cm of {(0,0)}, align=center, text=orange!80!black] {\textbf{2. Backward Stochastic Cone} ($\tau : 0 \to T_1$)\\\footnotesize Integrate $M$ OU paths $\tX^{(m)}(\tau)$ \& Jacobians $\bJ^{(m)}(\tau)$};

    \node[draw=green!50!black, fill=green!8, rounded corners=3pt, below=2.55cm of {(0,0)}, align=center, inner sep=5pt, text=green!45!black] {\textbf{3. Pull-Back, Ensemble Average \& Projection at $s = T_1$}\\[2pt]\footnotesize $\ub(\bx, T_1) = G_\ell * \mathbb{P}_0\left[\frac{1}{M}\sum_{m=1}^M (\hJ^{(m)})^T \ub(\tX^{(m)}(T_1), 0)\right]$};
\end{tikzpicture}
\caption{Schematic of one macro-step $[0, T_1]$ ($T_1 \lesssim \tau_\ell$) of the hybrid Eulerian--Lagrangian closure. \textbf{(1)} The unclosed Eulerian carrier predictor $\ubpred$ advances forward from the disk center to the target node along the centerline over $K$ sub-steps. \textbf{(2)} From target node $\bx$ at $s = T_1$ ($\tau = 0$), $M$ antithetic Ornstein--Uhlenbeck trajectories $\tX^{(m)}(\tau)$ and Jacobians $\bJ^{(m)}(\tau)$ are integrated backward to $s = 0$, fanning out symmetrically around the carrier path into a dispersion ball of radius $r(T_1) \sim \ell$. \textbf{(3)} Sampled initial velocity vectors are pulled forward via $(\hJ^{(m)})^T$, ensemble-averaged, and projected via $\mathbb{P}_0$ to reconstruct $\ub(\bx, T_1)$.}
\label{fig:macro_step}
\end{figure}

%%%

\subsection{Subfilter-Scale (SGS) Energy Flux Diagnostics and Dynamic $\varepsilon$ Closure}

The dual predictor--corrector structure yields both a global energy-transfer diagnostic and a local structural stress proxy without introducing an empirical eddy viscosity:

\begin{enumerate}
    \item \textbf{Macro-Step Net Energy Drain (Dynamic $\varepsilon$ Estimation):} Comparing the reconstructed field against the unclosed carrier predictor isolates the effective SGS tendency accumulated over $[0, T_1]$:
    \begin{equation}
        \bR_\ell(\bx, T_1) = \frac{\ub(\bx, T_1) - \ubpred(\bx, T_1)}{T_1},
        \label{eq:sgs_tendency}
    \end{equation}
    which captures the integrated divergence of the SGS stress tensor alongside finite-time and sampling errors. Taking the spatial inner product with $\ub$ and averaging over $\Omega$ eliminates conservative spatial transport terms, yielding a finite-time macro-step energy-drain estimate of the volume-averaged SGS energy flux $\langle \Pi_\ell \rangle = \langle -\tau_{ij}\overline{S}_{ij,\ell} \rangle$:
\begin{equation}
    \langle \Pi_\ell \rangle \approx \frac{1}{2T_1}\Big(\big\langle |\ubpred(T_1)|^2 \big\rangle - \big\langle |\ub(T_1)|^2 \big\rangle\Big),
    \label{eq:global_flux}
\end{equation}
which approximates the net inter-scale transfer up to finite-time resolved transport differences and Monte Carlo sampling errors. To prevent abrupt fluctuations in the dissipation estimate, we use a recursive relaxed update $\varepsilon_{n+1} = (1-\gamma)\varepsilon_n + \gamma\max(\langle \Pi_\ell \rangle_n,\varepsilon_{\min})$, where $n$ denotes the macro-step index, $0 < \gamma \leq 1$ controls the relaxation rate, and $\varepsilon_{\min} > 0$ prevents stochastic degeneracy. The updated value determines the Ornstein--Uhlenbeck noise amplitude $\sqrt{C_0\varepsilon_{n+1}}$ and timescale $\tau_{\ell,n+1} = (\ell^2/\varepsilon_{n+1})^{1/3}$ for the next macro-step. At $t = 0$, $\varepsilon_0$ is initialized from $U^3/L$ or a single fixed-point warm-up macro-step.

    \item \textbf{Pointwise Scale-Similar SGS Flux Proxy:} Because the pulled-back vectors $\bw^{(m)}(\bx)$ sample resolved velocity variations across a neighborhood of radius $r(T_1) \sim \ell$, their local ensemble covariance provides a scale-similar structural approximation to the SGS stress tensor (analogous to Bardina's scale-similarity model~\cite{bardina1980}):
    \begin{equation}
        \tau_{ij}^{\mathrm{model}}(\bx, T_1) = C_{\mathrm{sim}}\left[\frac{1}{M}\sum_{m=1}^{M} w_i^{(m)}(\bx) w_j^{(m)}(\bx) - \left(\frac{1}{M}\sum_{m=1}^{M} w_i^{(m)}(\bx)\right)\left(\frac{1}{M}\sum_{m=1}^{M} w_j^{(m)}(\bx)\right)\right],
        \label{eq:scale_sim_stress}
    \end{equation}
where $C_{\mathrm{sim}} \sim \mathcal{O}(1)$ calibrates the unresolved subfilter variance, making $\tau_{ij}^{\mathrm{model}}$ a structural scale-similar proxy rather than an exact filtered velocity covariance. Contracting with the resolved strain-rate tensor $\overline{S}_{ij,\ell} = \frac{1}{2}(\partial_j \overline{u}_{i,\ell} + \partial_i \overline{u}_{j,\ell})$ gives the Galilean-invariant pointwise flux proxy $\Pi_\ell^{\mathrm{model}}(\bx, T_1) = -\tau_{ij}^{\mathrm{model}} \overline{S}_{ij,\ell}$, capturing both forward cascade ($\Pi_\ell^{\mathrm{model}} > 0$) and local backscatter ($\Pi_\ell^{\mathrm{model}} < 0$).
\end{enumerate}

\subsection{Complete Macro-Step Algorithm}

Algorithm~\ref{alg:macro_step} summarizes the complete predictor--corrector workflow across a single macro-step $t \in [0, T_1]$, using the model parameters and quantities described above.

\begin{algorithm}[htbp]
\caption{Single Macro-Step Update of the Stochastic Backward-Cone Closure ($t : 0 \to T_1$)}
\label{alg:macro_step}
\begin{algorithmic}[1]
\Require Filtered field $\ub(\bx, 0)$, dissipation $\varepsilon_n$, scale $\ell$, sub-steps $K$ ($T_1 = K\Delta t \lesssim \tau_{\ell,n}$, $\tau_{\ell,n} = (\ell^2/\varepsilon_n)^{1/3}$), even ensemble $M$, relaxation $\gamma \in (0, 1]$, floor $\varepsilon_{\min} > 0$.
\Ensure Updated velocity $\ub(\bx, T_1)$, pointwise flux proxy $\Pi_\ell^{\mathrm{model}}(\bx, T_1)$, and dissipation $\varepsilon_{n+1}$.
\Statex \textbf{Stage 1: Forward Eulerian Carrier Predictor ($s : 0 \to T_1$)}
\State Set $\ubpred(\bx, 0) \leftarrow \ub(\bx, 0)$.
\For{$k = 0$ to $K - 1$}
    \State Advance $\ubpred(\bx, s_k) \to \ubpred(\bx, s_{k+1})$ via Eq.~\eqref{eq:carrier_pde}; store $\bG(\bx, s_{k+1}) = \nabla \ubpred(\bx, s_{k+1})$.
\EndFor
\Statex \textbf{Stage 2: Backward Stochastic Cone ($\tau = T_1 - s : 0 \to T_1$)}
\For{all target grid nodes $\bx$ \textbf{in parallel}}
    \For{$m = 1$ to $M/2$}
        \State Set $\tX^{(m,\pm)}(0) = \bx$, $\bJ^{(m,\pm)}(0) = \bI$; draw $\bv'^{(m)}(0) \sim \mathcal{N}(\bm{0}, \sigma_{u,n}^2 \bI)$ with $\bv'^{(m,\pm)}(0) = \pm \bv'^{(m)}(0)$.
        \For{$k = 0$ to $K - 1$}
            \State Draw $\Delta \bW_k^{(m)} \sim \mathcal{N}(\bm{0}, \Delta t\,\bI)$ with $\Delta \bW_k^{(m,\pm)} = \pm \Delta \bW_k^{(m)}$.
            \State Advance $(\bv'^{(m,\pm)}, \tX^{(m,\pm)}, \bJ^{(m,\pm)})$ over $\tau_k \to \tau_{k+1}$ via 2nd-order Heun (Eqs.~\eqref{eq:ou_vel}--\eqref{eq:jacobian_ode}).
        \EndFor
        \State Normalize Jacobian: $\hJ^{(m,\pm)} \leftarrow \bJ^{(m,\pm)}(T_1) / \det\big(\bJ^{(m,\pm)}(T_1)\big)^{1/3}$.
        \State Pull back velocity: $\bw^{(m,\pm)}(\bx) \leftarrow \big(\hJ^{(m,\pm)}\big)^T \ub\big(\tX^{(m,\pm)}(T_1), 0\big)$.
    \EndFor
\EndFor
\Statex \textbf{Stage 3: Ensemble Reconstruction \& Relaxed Dissipation Update}
\State Reconstruct $\ub(\bx, T_1) \leftarrow G_\ell * \mathbb{P}_0 \left[\frac{1}{M}\sum_{m=1}^{M} \bw^{(m)}(\bx)\right]$ via Eq.~\eqref{eq:reconstruct}.
\State Compute stress proxy $\tau_{ij}^{\mathrm{model}}(\bx, T_1)$ via Eq.~\eqref{eq:scale_sim_stress} and flux $\Pi_\ell^{\mathrm{model}}(\bx, T_1) = -\tau_{ij}^{\mathrm{model}}\overline{S}_{ij,\ell}$.
\State Update $\langle \Pi_\ell \rangle_n \leftarrow \frac{1}{2T_1}\big(\langle |\ubpred(T_1)|^2 \rangle - \langle |\ub(T_1)|^2 \rangle\big)$.
\State Update $\varepsilon_{n+1} \leftarrow (1-\gamma)\varepsilon_n + \gamma\max(\langle \Pi_\ell \rangle_n,\varepsilon_{\min})$.
\end{algorithmic}
\end{algorithm}

%%%%%
\section{Computational Complexity, Error Analysis, and Comparative Assessment}

To quantify the computational requirements of the proposed closure, consider a canonical homogeneous isotropic turbulence benchmark resolved on a $4096^3$ DNS grid ($N_{\mathrm{DNS}} = 4096$) and Gaussian-filtered at wavenumber $N_f = 128$ ($\ell = L/128 = 32\,\Delta x_{\mathrm{DNS}}$). At $\CFL = 0.5$, the separation time is $\tau_\ell \approx 0.039\,T_L \approx 20\,\Delta t_{\mathrm{DNS}}$, establishing a representative macro-step of $T_1 = 20\,\Delta t_{\mathrm{DNS}}$ ($K = 20$).

Because $\overline{\bu}_{128}$ decays super-exponentially for $k > 128$, the carrier predictor and backward-cone interpolation are executed on a de-aliased $256^3$ grid ($N_c = 256$, providing a $2\times$ oversampling factor relative to the filter cutoff), reducing spatial degrees of freedom by $(4096/256)^3 = 4096\times$. Storing $K + 1 = 21$ snapshots of the 12 single-precision carrier fields (3 velocity and 9 gradient components) on $256^3$ requires $21 \times 12 \times 256^3 \times 4\text{ bytes} \approx 1.69\text{ GB}$ ($1.57\text{ GiB}$), while total working memory is estimated at $\sim 16\text{--}20\text{ GB}$ once particle states, FFT workspaces, and temporary buffers are included.

\begin{table}[bth]
\centering
\caption{Estimated computational cost and physical fidelity per macro-step ($T_1 = 20\,\Delta t_{\mathrm{DNS}}$) for a canonical $4096^3$ DNS benchmark filtered at $N_f = 128$ ($N_f^3 = 2.10 \times 10^6$ filter-scale modes), executed on a de-aliased $N_c = 256$ coarse grid with $K = 20$ and $M = 32$. FLOP counts are order-of-magnitude estimates, not measured benchmarks.}
\label{tab:complexity}
\small
\begin{tabularx}{\textwidth}{lXXX}
\toprule
\textbf{Metric (per $T_1$)} & \textbf{Full $4096^3$ DNS} & \textbf{Truncated ($256^3$)} & \textbf{Backward-Cone ($256^3$)} \\
\midrule
Active Grid Nodes & $6.87 \times 10^{10}$ & $1.68 \times 10^7$ & $1.68 \times 10^7$ \\
Spatial Reduction & $1\times$ & $4096\times$ & $4096\times$ \\
Particle Integration & None & None & $1.07 \times 10^{10}$ particle-steps \\
Compute per Macro-Step & $\sim 0.2\text{--}2\text{ PFLOPs}$ & $\sim 0.1\text{--}1\text{ TFLOP}$ & $\sim 1\text{--}4\text{ TFLOPs}$ \\
Est.\ Compute Reduction & $1\times$ & $\sim 200\text{--}20,000\times$ & $\sim 50\text{--}2,000\times$ \\
Memory Footprint & $\sim 1\text{--}3\text{ TB}$ (cluster) & $\sim 0.1\text{--}1\text{ GB}$ & $\sim 16\text{--}20\text{ GB}$ (1 GPU) \\
Communication & Global distributed FFTs & Local/distributed FFTs & Local particle cones (no MPI) \\
Inertial-Range Transfer & Resolved to DNS cutoff & Fails (spectral pile-up) & Modeled stochastically \\
Long-Time Stability & DNS-resolution dependent & Unstable ($k^2$ tail) & Requires rollout validation \\
$\ReNum \to \infty$ Limit & Unattainable & Missing SFS closure & Intended asymptotic framework \\
\bottomrule
\end{tabularx}
\end{table}

\subsection{Error Mechanisms and Convergence Properties}

\begin{itemize}
    \item \textbf{Suppression of Spectral Blocking:} In an unclosed $256^3$ simulation, forward nonlinear energy transfer accumulates at $k_c \sim 128$ within $t \sim \tau_\ell$, corrupting the $k^{-5/3}$ spectrum toward statistical equipartition ($E(k) \propto k^2$). Spatial averaging over the backward dispersion ball of radius $r(T_1) \sim \ell$ provides the missing dissipative drain while preserving non-local strain--vorticity alignment via $\hJ^T$.

    \item \textbf{Carrier Truncation Error:} Because the unclosed carrier predictor is re-initialized at every macro-step $T_1 \lesssim \tau_\ell$, phase and amplitude errors in $\ubpred(s)$ remain bounded prior to stochastic correction, with formal $\mathcal{O}((T_1/\tau_\ell)^2)$ scaling contingent on consistency and stability analysis.

    \item \textbf{Monte Carlo Variance Control:} Statistical sampling error decays as $\mathcal{O}(M^{-1/2})$. Pairing trajectories in antithetic variates $(\pm \bv'^{(m)}(0), \pm \dd\bW_\tau^{(m)})$~\cite{kloeden1992} reduces variance when paired contributions remain correlated, enabling practical ensemble sizes ($M = 16\text{--}32$) alongside trilinear interpolation on the $2\times$-oversampled $256^3$ grid.
\end{itemize}
Extensive numerical validation, \emph{a-priori} subfilter flux comparisons against filtered DNS benchmarks, and \emph{a-posteriori} multi-step rollout tests are deferred to eventual companion studies.

%%%%%
\section{Integration with Scientific Machine Learning (SciML)}

Purely data-driven neural PDE surrogates---such as convolutional neural networks, U-Nets, or Fourier Neural Operators---frequently exhibit numerical instability during autoregressive rollouts and violate fundamental conservation laws when trained to predict turbulent velocity increments directly. Embedding machine learning within the stochastic Lagrangian backward-cone formulation provides a physics-informed inductive bias that decouples learned subfilter stochasticity from macroscopic conservation constraints.

\subsection{Architectural Separation: Physics-Preserving Outer Operator}

Rather than predicting the updated velocity field $\ub(\bx, T_1)$ as an unconstrained regression target, a neural network parameterized by weights $\theta$ is restricted exclusively to governing the subfilter trajectory drift and dispersion inside the backward cone:
\begin{equation}
    \dd\bv'^{(m)}(\tau) = \left[-\frac{\bv'^{(m)}(\tau)}{\tau_\ell} + \bfnn_\theta\big(\bG(\tX^{(m)}(\tau), T_1 - \tau), \bv'^{(m)}(\tau)\big)\right]\dd\tau + \bSigma_\theta\big(\bG(\tX^{(m)}(\tau), T_1 - \tau)\big)\,\dd\bW_\tau^{(m)}.
    \label{eq:neural_sde}
\end{equation}
Because the outer reconstruction layer retains the unimodular pull-back $(\hJ^{(m)})^T$, ensemble averaging, and zero-mode-preserving Leray projection $\mathbb{P}_0$, discrete kinematic incompressibility ($\nabla \cdot \ub = 0$) and global momentum conservation hold by construction whenever the numerical filter and projection preserve the zero mode. Galilean invariance holds whenever $\bfnn_\theta$ and $\bSigma_\theta$ depend strictly on Galilean-invariant inputs, while spatial locality over $r(T_1) \sim \ell$ ensures compatibility across periodic domains.

\subsection{Modeling Multifractal Intermittency via Tensor Invariants}

Standard analytical Ornstein--Uhlenbeck closures assume locally isotropic, Gaussian subfilter fluctuations parameterized solely by a scalar dissipation rate $\varepsilon$. However, high-Reynolds-number turbulence exhibits pronounced spatial and temporal intermittency driven by coherent vortex filaments and sheets, producing heavy-tailed, anisotropic Lagrangian dispersion cones. To capture this multifractal structure while preserving $\mathrm{SO}(3)$ rotational equivariance, we construct a \textbf{tensor-basis neural network (TBNN)}~\cite{ling2016} conditioned on the local resolved strain-rate tensor $\overline{\bS}_\ell = \frac{1}{2}(\bG + \bG^T)$ and rotation-rate tensor $\overline{\bOmega}_\ell = \frac{1}{2}(\bG - \bG^T)$:

\begin{itemize}
    \item \textbf{Symmetric Scalar Integrity Basis Inputs:} The network ingests the five independent polynomial rotational invariants of $(\overline{\bS}_\ell, \overline{\bOmega}_\ell)$---namely $\tr(\overline{\bS}_\ell^2)$, $\tr(\overline{\bS}_\ell^3)$, $\tr(\overline{\bOmega}_\ell^2)$, $\tr(\overline{\bS}_\ell\overline{\bOmega}_\ell^2)$, and $\tr(\overline{\bS}_\ell^2\overline{\bOmega}_\ell^2)$---alongside dimensionless scale ratios.

    \item \textbf{Equivariant Positive-Semidefinite Diffusion Tensor:} The anisotropic diffusion matrix $\bSigma_\theta(\bG) \in \mathbb{R}^{3\times 3}$ is constructed via a symmetric tensor-basis factor $\bB_\theta(\bG)$ expanded in frame-indifferent symmetric bases ($\bI, \overline{\bS}_\ell, \overline{\bS}_\ell^2, \overline{\bOmega}_\ell^2, \overline{\bS}_\ell\overline{\bOmega}_\ell - \overline{\bOmega}_\ell\overline{\bS}_\ell$) weighted by scalar invariant neural outputs, setting $\bSigma_\theta \bSigma_\theta^T = 2\bB_\theta \bB_\theta^T$ to guarantee positive semi-definiteness and exact $\mathrm{SO}(3)$ equivariance.
\end{itemize}

Figure~\ref{fig:sciml_arch} illustrates how this equivariant subfilter network is embedded within the physics-constrained outer reconstruction operator.

%%%
\begin{figure}[t]
\centering
\resizebox{\textwidth}{!}{%
\begin{tikzpicture}[>=Stealth, font=\footnotesize,
    box/.style={draw, rounded corners=3pt, align=center, inner sep=5pt, minimum height=1.15cm}]
    \begin{scope}[yshift=-3pt]
        \node[box, fill=blue!6, draw=blue!60!black] (grad) {\textbf{Carrier Gradient $\bG$}\\[2pt]$\overline{\bS}_\ell = \frac{1}{2}(\bG + \bG^T)$\\$\overline{\bOmega}_\ell = \frac{1}{2}(\bG - \bG^T)$};

        \node[box, fill=blue!6, draw=blue!60!black, below=0.65cm of grad] (inv) {\textbf{5 Scalar Invariants}\\[2pt]$\tr(\overline{\bS}_\ell^2), \tr(\overline{\bS}_\ell^3), \tr(\overline{\bOmega}_\ell^2),$\\$\tr(\overline{\bS}_\ell\overline{\bOmega}_\ell^2), \tr(\overline{\bS}_\ell^2\overline{\bOmega}_\ell^2)$};

        \node[box, fill=orange!10, draw=orange!75!black, right=2.55cm of grad] (sde) {\textbf{Backward Neural SDE} ($\tau : 0 \to T_1$)\\[2pt]$\dd\bv'^{(m)} = \left(-\frac{\bv'^{(m)}}{\tau_\ell} + \bfnn_\theta\right)\dd\tau + \bSigma_\theta(\bG)\,\dd\bW_\tau^{(m)}$\\[2pt]$\Longrightarrow \;\tX^{(m)}(T_1), \;\hJ^{(m)}$};

        \node[box, fill=orange!10, draw=orange!75!black, right=2.55cm of inv] (tbnn) {\textbf{Tensor-Basis NN (TBNN)}\\[2pt]Contracts scalar weights $w_\theta$\\with symmetric basis tensors};

        \node[box, fill=green!8, draw=green!50!black, right=0.65cm of sde] (outer) {\textbf{Analytical Pull-Back}\\\textbf{\& Leray Projection}\\[2pt]$\bw^{(m)} = (\hJ^{(m)})^T \ub(\tX^{(m)}(T_1), 0)$\\[2pt]$\ub(\bx, T_1) = G_\ell * \mathbb{P}_0\left[\frac{1}{M}\sum_{m=1}^M \bw^{(m)}\right]$};

        \draw[->, thick] (grad) -- (inv);
        \draw[->, thick] (grad) -- node[above=2pt, font=\scriptsize] {$\bG$ (for $\bJ^{(m)}$)} (sde);
        \draw[->, thick, blue!60!black] (grad.south east) -- node[pos=0.45, above=1pt, sloped, font=\scriptsize, fill=white, inner sep=1.5pt] {Basis tensors} (tbnn.north west);
        \draw[->, thick] (inv) -- node[below=2pt, font=\scriptsize] {Invariants} (tbnn);
        \draw[->, thick, orange!75!black] (tbnn) -- node[right=2pt, font=\scriptsize] {$\bfnn_\theta, \bSigma_\theta$} (sde);
        \draw[->, thick] (sde) -- (outer);

        \begin{pgfonlayer}{background}
            \node[draw=orange!75!black, dashed, rounded corners=4pt, fit=(sde)(tbnn), inner sep=7pt,
                  label={[orange!75!black, font=\scriptsize\bfseries]above:Learned Subfilter Closure ($\mathrm{SO}(3)$-Equivariant)}] (innerbox) {};
        \end{pgfonlayer}
    \end{scope}

    \begin{pgfonlayer}{background}
        \node[draw=blue!65!black, thick, rounded corners=6pt, fit=(grad)(inv)(innerbox)(outer), inner xsep=11pt, inner ysep=14pt, yshift=3pt,
              label={[blue!65!black, font=\small\bfseries]above:Physics-Constrained Outer Operator ($\nabla \cdot \ub = 0$, Momentum \& Galilean Invariance)}] {};
    \end{pgfonlayer}
\end{tikzpicture}%
}
\caption{Hybrid physics--ML architecture of the differentiable backward-cone closure. Local strain and rotation tensors $(\overline{\bS}_\ell, \overline{\bOmega}_\ell)$ supply symmetric basis tensors and five $\mathrm{SO}(3)$-invariant scalars to a tensor-basis neural network (TBNN) parameterizing the subfilter drift $\bfnn_\theta$ and diffusion $\bSigma_\theta(\bG)$ inside the backward cone (dashed orange box). The outer reconstruction layer (solid blue box) retains the analytical unimodular Jacobian pull-back $(\hJ^{(m)})^T$, ensemble expectation, and zero-mode-preserving Leray projection $\mathbb{P}_0$, enforcing incompressibility and momentum conservation by construction.}
\label{fig:sciml_arch}
\end{figure}

%%%

\subsection{Differentiable Adjoint Training and Multi-Scale Loss Functions}

Because the $K$-step Heun integration, grid interpolation (piecewise-differentiable for trilinear schemes, or smooth with cubic B-splines), and spectral Leray projection use elementary differentiable operations, the macro-step operator $\mathcal{F}_\theta : \ub(\cdot, 0) \mapsto \ub(\cdot, T_1)$ supports end-to-end gradient training via pathwise reparameterization or continuous-time SDE adjoints~\cite{li2020} with $\mathcal{O}(1)$ memory scaling across sub-steps. Training against ground-truth filtered trajectories $\ub^{\mathrm{DNS}}$ extracted from high-resolution DNS datasets uses a composite physical loss leveraging the direct flux diagnostic from Section~3.4:
\begin{equation}
    \mathcal{L}(\theta) = \underbrace{\big\|\mathcal{F}_\theta(\ub(0)) - \ub^{\mathrm{DNS}}(T_1)\big\|_{L^2}^2}_{\text{Trajectory / Phase Accuracy}} + \lambda_E \sum_k \left(\log \frac{E_\theta(k, T_1)}{E^{\mathrm{DNS}}(k, T_1)}\right)^2 + \lambda_\Pi \underbrace{\big\|\Pi_{\ell,\theta} - \Pi_\ell^{\mathrm{DNS}}\big\|_{L^2}^2}_{\text{Inter-Scale Energy Flux}}.
    \label{eq:sciml_loss}
\end{equation}
Incorporating explicit spectral and subfilter energy-flux penalties suppresses high-wavenumber energy accumulation during multi-step rollouts and enforces accurate forward-cascade and backscatter statistics.

\subsection{Generative Surrogates and Neural Control Variates for Inference Acceleration}

While the backward-cone solver substantially reduces spatial degrees of freedom relative to full DNS, integrating $K$ sub-steps for $M$ particles per target grid node remains the primary runtime cost. Machine learning offers two complementary acceleration pathways:

\begin{enumerate}
    \item \textbf{Amortized Generative Cloud Sampling:} Rather than integrating the backward SDE iteratively across $K$ sub-steps at runtime, a conditional generative model---such as a Conditional Flow Matching network or denoising diffusion bridge---can be trained to sample the joint terminal landing coordinates and pull-back weights $\{\tX^{(m)}(T_1), \hJ^{(m)}\}_{m=1}^M$ directly in a single forward pass conditioned on local patches of $\ub(0)$ and $\ubpred(T_1)$.

    \item \textbf{Neural Control Variates for Variance Reduction:} A lightweight deterministic surrogate $\bu_{\mathrm{NN}}(\bx, T_1)$ can serve as a baseline predictor, while the stochastic backward cone computes the residual correction using a matched control-variate estimator so that the expectation of the reconstructed field remains strictly unbiased. By absorbing the smooth, predictable component of subfilter transport into the control variate, Monte Carlo variance is reduced, enabling converged statistics with far fewer stochastic trajectories per grid node.
\end{enumerate}

%%%%%
\section{Summary, Scope, and Open Questions}
We have presented a stochastic Lagrangian backward-cone closure bridging rigorous turbulence theory---the Constantin--Iyer probabilistic representation~\cite{constantin2008,constantin2011} and Eyink and Drivas's spontaneous stochasticity~\cite{eyink2015,drivas2017}---with efficient coarse-grid simulation. Coupling a short-window unclosed Eulerian carrier predictor ($T_1 \lesssim \tau_\ell$), finite-correlation-time backward Ornstein--Uhlenbeck trajectories designed to approximate inertial-range relative dispersion~\cite{pope1994,richardson1926,sawford2001}, unimodular tangent-linear deformation pull-backs, and energy-flux diagnostics yields four principal advantages:

\begin{enumerate}
\item \textbf{Asymptotic $\ReNum \to \infty$ Formulation:} Models inertial-range dispersion directly within the backward cone without an explicitly resolved viscous cutoff, targeting regimes inaccessible to finite DNS.

\item \textbf{Substantial Computational Reduction:} Compresses a canonical $4096^3$ DNS filtered at $N_f = 128$ onto a $256^3$ grid ($4096\times$ fewer spatial degrees of freedom) with locally integrated backward trajectory cones requiring no inter-node MPI communication.

\item \textbf{Self-Consistent SGS Flux Diagnostics:} Yields both net inter-scale energy transfer $\langle \Pi_\ell \rangle$ (enabling relaxed dynamic $\varepsilon$ updates) and local scale-similar stress and backscatter diagnostics without an empirical eddy-viscosity coefficient.

\item \textbf{Conservation-Constrained SciML Scaffold:} Provides an end-to-end differentiable, $\mathrm{SO}(3)$-equivariant architecture that decouples learned multifractal intermittency from discrete incompressibility and global momentum conservation.
\end{enumerate}

Unlike forward-in-time Filtered Density Function (FDF) Monte Carlo closures~\cite{pope1994,colucci1998}---which lack geometric deformation pull-backs---and deterministic characteristic-mapping or Lagrangian-averaged methods~\cite{holm1998,nave2010}---which lack spontaneous stochasticity in the inviscid limit---this framework unifies short-time Eulerian predictability, inertial-range stochastic dispersion, geometric velocity pull-backs, and equivariant machine learning in one coarse-grid formulation. Key open questions remain for this proposed framework: consistency of the stochastic reconstruction with the filtered Navier--Stokes equations, the exact link between ensemble averaging and the dissipative anomaly, and multi-step rollout stability. Comprehensive \emph{a-priori} comparisons against filtered $4096^3$ DNS data and \emph{a-posteriori} rollout tests will be essential to establish quantitative fidelity, robustness, and actual computational speedup.

\section*{Acknowledgments}
An artificial intelligence language model assisted in preparing this manuscript and deriving estimates. All ideas, formulations, and claims were conceived and approved by the author.


\begin{thebibliography}{99}

\bibitem{constantin2008}
P.~Constantin and G.~Iyer, ``A stochastic Lagrangian representation of the three-dimensional incompressible Navier--Stokes equations,'' \emph{Communications on Pure and Applied Mathematics}, vol.~61, no.~3, pp.~330--345, 2008.

\bibitem{eyink2015}
G.~L. Eyink and T.~D. Drivas, ``Spontaneous stochasticity and anomalous dissipation for Burgers equation,'' \emph{Journal of Statistical Physics}, vol.~158, no.~2, pp.~386--432, 2015.

\bibitem{drivas2017}
T.~D. Drivas and G.~L. Eyink, ``A Lagrangian fluctuation--dissipation relation for scalar turbulence. Part~I. Flows with no bounding walls,'' \emph{Journal of Fluid Mechanics}, vol.~829, pp.~153--189, 2017.

\bibitem{pope1994}
S.~B. Pope, ``On the relationship between stochastic Lagrangian models of turbulence and second-moment closures,'' \emph{Physics of Fluids}, vol.~6, no.~2, pp.~973--985, 1994.

\bibitem{richardson1926}
L.~F. Richardson, ``Atmospheric diffusion shown on a distance-neighbour graph,'' \emph{Proceedings of the Royal Society of London. Series~A}, vol.~110, no.~756, pp.~709--737, 1926.

\bibitem{sawford2001}
B.~L. Sawford, ``Turbulent relative dispersion,'' \emph{Annual Review of Fluid Mechanics}, vol.~33, pp.~289--317, 2001.

\bibitem{kolmogorov1941}
A.~N. Kolmogorov, ``The local structure of turbulence in incompressible viscous fluid for very large Reynolds numbers,'' \emph{Doklady Akademii Nauk SSSR}, vol.~30, pp.~301--305, 1941.

\bibitem{onsager1949}
L.~Onsager, ``Statistical hydrodynamics,'' \emph{Il Nuovo Cimento}, vol.~6, no.~Suppl~2, pp.~279--287, 1949.

\bibitem{lejan2002}
Y.~Le~Jan and O.~Raimond, ``Integration of Brownian vector fields,'' \emph{The Annals of Probability}, vol.~30, no.~2, pp.~826--873, 2002.

\bibitem{constantin2011}
P.~Constantin and G.~Iyer, ``A stochastic-Lagrangian approach to the Navier--Stokes equations in domains with boundary,'' \emph{The Annals of Applied Probability}, vol.~21, no.~4, pp.~1466--1492, 2011.

\bibitem{bardina1980}
J.~Bardina, J.~H. Ferziger, and W.~C. Reynolds, ``Improved subgrid-scale models for large-eddy simulation,'' \emph{AIAA Paper 80-1357}, 1980.

\bibitem{ling2016}
J.~Ling, A.~Kurzawski, and J.~Templeton, ``Reynolds averaged turbulence modelling using deep neural networks with embedded invariance,'' \emph{Journal of Fluid Mechanics}, vol.~807, pp.~155--166, 2016.

\bibitem{li2020}
X.~Li, T.-K.~L. Wong, R.~T.~Q. Chen, and D.~Duvenaud, ``Scalable gradients for stochastic differential equations,'' in \emph{Proceedings of the 23rd International Conference on Artificial Intelligence and Statistics (AISTATS)}, pp.~3870--3882, 2020.

\bibitem{kloeden1992}
P.~E. Kloeden and E.~Platen, \emph{Numerical Solution of Stochastic Differential Equations}. Berlin: Springer, 1992.

\bibitem{colucci1998}
P.~J. Colucci, F.~A. Jaberi, P.~Givi, and S.~B. Pope, ``Filtered density function for large eddy simulation of turbulent reacting flows,'' \emph{Physics of Fluids}, vol.~10, no.~2, pp.~499--515, 1998.

\bibitem{holm1998}
D.~D. Holm, J.~E. Marsden, and T.~S. Ratiu, ``Euler--Poincar\'e models of ideal fluids with nonlinear dispersion,'' \emph{Physical Review Letters}, vol.~80, no.~19, pp.~4173--4176, 1998.

\bibitem{nave2010}
J.-C. Nave, R.~R. Rosales, and B.~Seibold, ``A gradient-augmented level set method with an optimally local, coherent advection scheme,'' \emph{Journal of Computational Physics}, vol.~229, no.~10, pp.~3802--3827, 2010.

\bibitem{yeung2002}
P.~K. Yeung, ``Lagrangian investigations of turbulence,'' \emph{Annual Review of Fluid Mechanics}, vol.~34, pp.~115--142, 2002.

\end{thebibliography}
\end{document}